\documentclass[12pt]{article}
\usepackage{amsmath,amssymb,amsthm,amsxtra,overpic,bbm,bm,epsfig,ulem}
\usepackage{color}
\usepackage{cite}

\usepackage{hyperref}
\usepackage{url}

\def\thefootnote{\fnsymbol{footnote}}

\begin{document}

\vspace{0.2cm}

\begin{center}
{\large\bf A right CKM unitarity triangle with $\beta = \pi/8$}
\end{center}

\vspace{0.1cm}

\begin{center}
{\bf Jean-Marc G$\bf\acute{e}$rard}$^{a,}$\footnote{Email:
jean-marc.gerard@uclouvain.be}, ~
{\bf Zhi-zhong Xing}$^{b,c,d,}$\footnote{Email: xingzz@ihep.ac.cn} \\
$^a${\small Centre for Cosmology, Particle Physics and Phenomenology (CP3), \\
Universit$\rm\acute{e}$ Catholique de Louvain, B-1348, Louvain-la-Neuve,
Belgium} \\
$^b${\small Institute of High Energy Physics, Chinese Academy of
Sciences, Beijing 100049, China} \\
$^c${\small School of Physical Sciences, University of Chinese Academy of
Sciences, Beijing 100049, China} \\
$^d${\small Center of High Energy Physics, Peking University,
Beijing 100871, China} 
\end{center}

\vspace{1.5cm}

\begin{abstract}
Adopting a unique parametrization of the Cabibbo-Kobayashi-Maskawa
(CKM) quark flavor mixing matrix $V$ that assures the CP-violating phase
to be located in its four ``corner" elements, we take a fresh look at the
unitarity triangle defined by $V^{}_{ud} V^*_{ub} + V^{}_{td} V^*_{tb}
+ V^{}_{td} V^*_{tb} = 0$ in the complex plane with a real base $V^{}_{cd} V^*_{cb}$.
We explore the ``magic" limit of this triangle whose inner angles
are $\alpha = \pi/2$, $\beta = \pi/8$ and $\gamma = 3\pi/8$, and examine
how it is interrelated with the layered structure and off-diagonal asymmetry
of $V$.
\end{abstract}

\begin{flushleft}
\hspace{0.8cm} PACS number(s): 14.60.Pq, 13.10.+q, 25.30.Pt \\
\hspace{0.8cm} Keywords: Quark flavor mixing, CP violation,
CKM unitarity triangle,
\end{flushleft}

\def\thefootnote{\arabic{footnote}}
\setcounter{footnote}{0}

\newpage

\setcounter{equation}{0}
\section{Introduction}

\begin{figure}[t]
\begin{center}
\includegraphics[width=7.3cm]{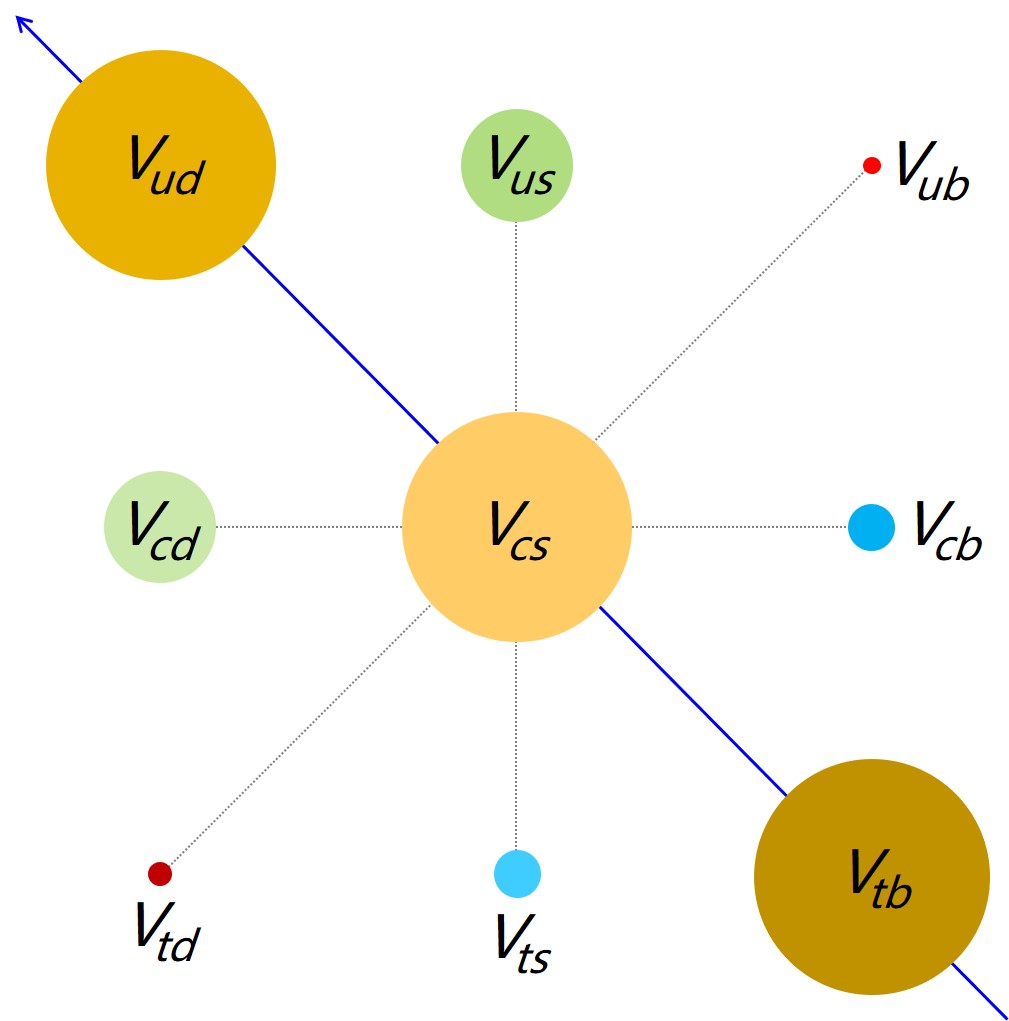}
\vspace{-0.2cm}
\caption{An illustration of the relative magnitudes of nine CKM matrix
elements, where the colored area of each circle is proportional to
$|V^{}_{\alpha i}|$ (for $\alpha = u, c, t$ and $i = d, s, b$) on the
same scaling, and the modulus of a darker element is slightly larger
than the modulus of its lighter counterpart(s) belonging to the same
color system on or about the blue axis.}
\label{fig1}
\end{center}
\end{figure}

Quark flavor mixing and CP violation emerge as a natural consequence of the
standard electroweak model in which the three-family quark fields
interact with both the Higgs and gauge fields, and they are uniquely
described by the $3\times 3$ unitary Cabibbo-Kobayashi-Maskawa (CKM)
matrix $V$ in the weak charged-current interactions~\cite{Cabibbo:1963yz,
Kobayashi:1973fv,ParticleDataGroup:2026},
\begin{eqnarray}
-{\cal L}^{}_{\rm cc} = \frac{g^{}_{\rm w}}{\sqrt{2}} \
\overline{\left(u \hspace{0.3cm} c \hspace{0.3cm} t
\right)^{}_{\hspace{0.05cm} \rm L}} \ \gamma^\mu \
V \left(\begin{matrix} d \cr s \cr b\end{matrix}
\right)^{}_{\hspace{-0.1cm}\rm L} W^+_\mu
+ {\rm h.c.} \; ,
\label{1.1}
%     (1.1)
\end{eqnarray}
where the quark fields are in their mass eigenstates. With the help of
current experimental data, the moduli of $V^{}_{\alpha i}$ (for $\alpha = u, c, t$
and $i = d, s, b$) have been determined to a surprisingly good degree of
accuracy~\cite{ParticleDataGroup:2026}:
\begin{eqnarray}
&& \big|V^{}_{ud}\big| = 0.97431 \pm 0.00016 \; , \quad
\big|V^{}_{cs}\big| = 0.97345 \pm 0.00016 \; , \quad
\big|V^{}_{tb}\big| = 0.999115^{+0.000029}_{-0.000034} \; ;
\hspace{0.5cm}
\nonumber \\
&& \big|V^{}_{us}\big| = 0.22517 \pm 0.00068 \; , \quad
\big|V^{}_{cd}\big| = 0.22503 \pm 0.00068 \; ;
\nonumber \\
&& \big|V^{}_{cb}\big| = 0.04189^{+0.00081}_{-0.00069} \; , \quad
\big|V^{}_{ts}\big| = 0.04117^{+0.00079}_{-0.00068} \; ;
\nonumber \\
&& \big|V^{}_{ub}\big| = 0.003763^{+0.000088}_{-0.000083} \; , \quad
\big|V^{}_{td}\big| = 0.00863^{+0.00019}_{-0.00017} \; ,
\label{1.2}
%     (1.2)
\end{eqnarray}
which can be intuitively illustrated in Fig.~\ref{fig1}. From
Eq.~(\ref{1.2}), it is obvious that the nine elements of $V$
possess a four-layer
hierarchy: $|V^{}_{tb}| > |V^{}_{ud}| > |V^{}_{cs}| \gg
|V^{}_{us}| > |V^{}_{cd}| \gg |V^{}_{cb}| > |V^{}_{ts}| \gg
|V^{}_{td}| > |V^{}_{ub}|$, and hence a cute expansion of $V$
is feasible in powers of a small parameter like $\lambda =
|V^{}_{us}|$ suggested by Wolfenstein~\cite{Wolfenstein:1983yz}.
On the whole $V$ looks essentially symmetrical about its
$V^{}_{ud}$-$V^{}_{cs}$-$V^{}_{tb}$ axis, but the observed ratio
$|V^{}_{td}|/|V^{}_{ub}| \simeq 2.3$ indicates that these two
smallest CKM matrix elements actually characterize a non-negligible
off-diagonal asymmetry of $V$. In any case the leading-order pattern
of $V$ is simply the $3\times 3$ identity matrix $I$, implying that
$V$ might naturally originate from a possible structural parallelism
between the up- and down-type quark
sectors~\cite{Weinberg:1977hb,Fritzsch:1977za,Fritzsch:1977vd}.

Thanks to the CKM unitarity, weak CP violation in the quark
sector arises from an irremovable (basis-dependent) phase
parameter of $V$ but its strength is universally (basis-independently)
measured by the
Jarlskog rephasing invariant ${\cal J} \equiv {\rm Im}\left(V^{}_{ud}
V^{}_{cs} V^*_{us} V^*_{cd}\right) = {\rm Im}\left(V^{}_{us} V^{}_{cb}
V^*_{ub} V^*_{cs}\right) = \cdots$~\cite{Jarlskog:1985ht,Wu:1985ea,
Fritzsch:1999ee}. We find that the magnitude of ${\cal J}$ can be well
estimated in terms of the four ``corner" elements of $V$ as shown in
Fig.~\ref{fig1}, namely
\begin{eqnarray}
{\cal J} = {\rm Im}\left(V^{}_{tb} V^{}_{ud} V^*_{td} V^*_{ub}\right)
\propto |V^{}_{ud}| \cdot |V^{}_{ub}| \cdot |V^{}_{td}| \cdot
|V^{}_{tb}| \simeq 3.16 \cdot 10^{-5} \; ,
\label{1.3}
%     (1.3)
\end{eqnarray}
which is in good agreement with the recent global-fit result
${\cal J} = \left(3.16^{+0.13}_{-0.11}\right) \times 10^{-5}$
reported by the Particle Data Group~\cite{ParticleDataGroup:2026}.
Such an intriguing agreement implies that the two vectors
${\bf v}^{}_u \equiv V^{}_{ud} V^*_{ub}$ and
${\bf v}^{}_t \equiv V^{}_{td} V^*_{tb}$ must be nearly perpendicular
to each other in the complex plane (i.e., their intersection angle
$\alpha \equiv \arg\left(-{\bf v}^{}_t/{\bf v}^{}_u\right)$
must be close to $\pi/2$), and thus it provides a
{\it model-independent} support to the earlier phenomenological
conjecture $\alpha \simeq \pi/2$~\cite{Fritzsch:1995nx,Delepine:1997de,
Fritzsch:1997fw,Xing:2009eg}.
%%%%%%%%%%%%%%%%%%%%%%%%%%%%%%%%%%%%%%%%%%%%%%%%%%%%%%%%%%%%%%%%%%%%%%%%

\begin{figure}[t]
\begin{center}
\includegraphics[width=6.3cm]{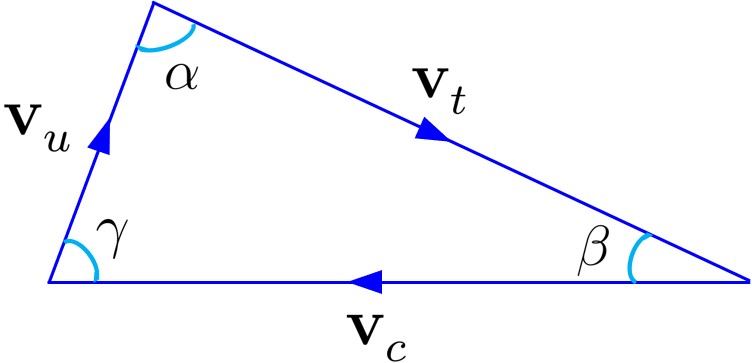}
\vspace{-0.2cm}
\caption{The CKM unitarity triangle defined by
$V^{}_{ud} V^*_{ub} + V^{}_{cd} V^*_{cb} + V^{}_{td} V^*_{tb} = 0$
in the complex plane, where ${\bf v}^{}_u \equiv V^{}_{ud} V^*_{ub}$,
${\bf v}^{}_c \equiv V^{}_{cd} V^*_{cb}$ and
${\bf v}^{}_t \equiv V^{}_{td} V^*_{tb}$.}
\label{fig2}
\end{center}
\end{figure}

Note that $\alpha$ is just one of the three inner angles of the
CKM unitarity triangle defined by the orthogonality relation
$V^{}_{ud} V^*_{ub} + V^{}_{cd} V^*_{cb} + V^{}_{td} V^*_{tb} = 0$ in the
complex plane, as illustrated in Fig.~\ref{fig2}. The other two angles
$\beta \equiv \arg\left(-{\bf v}^{}_c/{\bf v}^{}_t\right)$ and
$\gamma \equiv \arg\left(-{\bf v}^{}_u/{\bf v}^{}_c\right)$ with
${\bf v}^{}_c \equiv V^{}_{cd} V^*_{cb}$ are also important for exploring CP
violation in various $b$-quark decays~\cite{Buras:2022nfn}, and today's
precision measurements support $\beta \simeq \pi/8$ and $\gamma \simeq
3\pi/8$ as two good approximations~\cite{Harrison:2025rkp,Barger:2026oop,
Arkani-Hamed:2026uos}. Such a ``magic" {\it right} unitarity triangle is
an appealing starting point for model building based on an
underlying flavor symmetry, and its dependence on the structure and
parameter correlation of $V$ deserves a careful study.

The present work aims to take a fresh look at the geometry of the
CKM unitary triangle and its interesting limit to become ``magic",
and examine how the layered structure of quark flavor mixing
is interrelated with the magic right unitarity triangle by
taking advantage of a unique Euler-like parametrization of $V$ proposed
by us in 2012~\cite{Gerard:2012ft}. The most
salient feature of our parametrization is that its three flavor mixing
angles $\theta^{}_x$, $\theta^{}_y$ and $\theta^{}_z$ are all of
${\cal O}(10^\circ)$, while its nontrivial CP-violating phase $\phi$ is
only of ${\cal O}(1^\circ)$ and located in the four ``corner" elements
of $V$. That is why we can safely expand $V$ in powers
of these four small flavor parameters or their proper combinations
to exhibit its fine layered structure, an approach which
is rather different from the traditional Wolfenstein expansion of $V$.
In this way we show that the magic results $\alpha \simeq \pi/2$ and
$\beta \simeq \pi/8$ may naturally emerge if the conditions
$\phi \simeq \sin^2\theta^{}_x/\left(2\sqrt{2}\right)$ and
$\theta^{}_y - \theta^{}_z \simeq \sin^3\theta^{}_x/\left(2\sqrt{2}\right)$
are satisfied, implying an intrinsic correlation between the
off-diagonal asymmetry and the CP-violating phase of $V$. To illustrate,
we present an ansatz for Hermitian quark mass matrices whose textures obey
the up-down parallelism and can be fully fixed with the observable
quark flavor parameters.
%%%%%%%%%%%%%%%%%%%%%%%%%%%%%%% Figure 2 %%%%%%%%%%%%%%%%%%%%%%%%%%%%%%%
%%%%%%%%%%%%%%%%%%%%%%%%%%%%%%%%%%%%%%%%%%%%%%%%%%%%%%%%%%%%%%%%%%%%%%%%

\setcounter{equation}{0}
\section{Geometry of the unitarity triangle}

To deeply understand the structural features of the CKM matrix $V$ and
its possible magic right unitarity triangle, let us adopt
the following Euler-like parametrization of $V$ in a particular
phase convention that assures the CP-violating phase $\phi$ to be
located in the four ``corner" elements and the vector
${\bf v}^{}_c \equiv V^{}_{cd} V^*_{cb}$
to be real in the complex plane~\cite{Gerard:2012ft}:
\begin{eqnarray}
V \hspace{-0.25cm} & = & \hspace{-0.25cm}
\left( \begin{matrix} c^{}_y & 0 & s^{}_y \cr
0 & \hspace{0.115cm} 1 \hspace{0.115cm} & 0 \cr -s^{}_y & 0 & c^{}_y \cr
\end{matrix} \right)
\left( \begin{matrix} c^{}_x & s^{}_x & 0 \cr
-s^{}_x & c^{}_x & 0 \cr
0 & 0 & e^{-{\rm i}\phi} \cr\end{matrix} \right)
\left( \begin{matrix} c^{}_z & 0 & -s^{}_z \cr
0 & \hspace{0.115cm} 1 \hspace{0.115cm} & 0 \cr s^{}_z & 0 & c^{}_z \cr
\end{matrix} \right)
\nonumber \\
\hspace{-0.25cm} & = & \hspace{-0.25cm}
\left( \begin{matrix} c^{}_x c^{}_y c^{}_z + s^{}_y s^{}_z e^{-{\rm i}\phi}
& s^{}_x c^{}_y & -c^{}_x c^{}_y s^{}_z + s^{}_y c^{}_z e^{-{\rm i}\phi} \cr
-s^{}_x c^{}_z & c^{}_x & s^{}_x s^{}_z \cr
-c^{}_x s^{}_y c^{}_z + c^{}_y s^{}_z e^{-{\rm i}\phi} & -s^{}_x s^{}_y
& c^{}_x s^{}_y s^{}_z + c^{}_y c^{}_z e^{-{\rm i}\phi} \cr\end{matrix}
\right) \; , \hspace{0.4cm}
\label{2.1}
%     (2.1)
\end{eqnarray}
where $c^{}_x \equiv \cos\theta^{}_x$ and $s^{}_x \equiv \sin\theta^{}_x$
with $\theta^{}_x$ lying in the first quadrant, and so on. Confronting
this parametrization with the central values of $|V^{}_{\alpha i}|$
(for $\alpha = u, c, t$ and $i = d, s, b$) listed in Eq.~(\ref{1.1}),
we easily arrive at the numerical results
\begin{eqnarray}
\theta^{}_x \simeq 13.23^\circ \; , \quad
\theta^{}_y \simeq 10.36^\circ \; , \quad
\theta^{}_z \simeq 10.55^\circ \; , \quad
\phi \simeq 1.12^\circ \; .
\label{2.2}
%     (2.2)
\end{eqnarray}
It is obvious that the three flavor mixing angles are of the same
order and the CP-violating phase $\phi$ is remarkably small. One
nice feature of this unique parametrization is that the off-diagonal
asymmetries shown in Fig.~\ref{fig1} are all controlled by the
difference between $\theta^{}_z$ and $\theta^{}_y$:
\begin{eqnarray}
|V^{}_{us}|^2 - |V^{}_{cd}|^2 =
|V^{}_{cb}|^2 - |V^{}_{ts}|^2 =
|V^{}_{td}|^2 - |V^{}_{ub}|^2
= s^2_x \left(s^2_z - s^2_y\right) \simeq 6.20 \times 10^{-5} \; .
\label{2.3}
%     (2.3)
\end{eqnarray}
Another nice feature of our parametrization is that
${\bf v}^{}_c = -s^2_x c^{}_z s^{}_z$ is real and can
automatically serve as the base of the unitarity triangle defined by
${\bf v}^{}_u + {\bf v}^{}_c + {\bf v}^{}_t = 0$ and
illustrated in Fig.~\ref{fig2}
%%%%%%%%%%%%%%%%%%%%%%%%%%%%%%%%%%%%%%%%%%%%%%%%%%%%%%%%%%%%%%%%%%%%%%%%%
\footnote{Here it is worth pointing out that our parametrization of $V$ can
also guarantee Fig.~\ref{fig2}'s ``twin" unitarity triangle defined by the
orthogonality relation $V^{}_{ud} V^*_{td} + V^{}_{us} V^*_{ts} + V^{}_{ub}
V^*_{tb} = 0$ to have a real base $V^{}_{us} V^*_{ts} = -s^2_x c^{}_y s^{}_y$.
These two CKM unitarity triangles share the same inner angle $\alpha$, and
their fine differences are exactly characterized by the inequality
$\theta^{}_y \neq \theta^{}_z$ which measures the off-diagonal asymmetry of
the CKM matrix $V$ (see a detailed analysis with the help of the Wolfenstein
parametrization in Ref.~\cite{Xing:2019tsn}).}
%%%%%%%%%%%%%%%%%%%%%%%%%%%%%%%%%%%%%%%%%%%%%%%%%%%%%%%%%%%%%%%%%%%%%%%%%%
As a straightforward consequence, we arrive at
\begin{eqnarray}
{\rm Im} \left({\bf v}^{}_u + {\bf v}^{}_t\right) =
- {\rm Im} {\bf v}^{}_c = 0 \; ,
\quad
{\rm Re} \left({\bf v}^{}_u + {\bf v}^{}_t\right) =
- {\rm Re} {\bf v}^{}_c \; .
\label{2.4}
%     (2.4)
\end{eqnarray}
which are also transparent in view of Fig.~\ref{fig2}. In fact,
${\rm Im} {\bf v}^{}_u = -{\rm Im}{\bf v}^{}_t$ is just the height
of this CKM unitarity triangle. So the Jarlskog invariant of CP
violation can simply be calculated from
\begin{eqnarray}
{\cal J} = {\rm Im} {\bf v}^{}_u \cdot \left|{\bf v}^{}_c\right| =
\left(-{\rm Im}{\bf v}^{}_t\right) \cdot \left|{\bf v}^{}_c\right| =
c^{}_x s^2_x c^{}_y s^{}_y c^{}_z s^{}_z \sin\phi \; .
\label{2.5}
%     (2.5)
\end{eqnarray}
In other words, ${\cal J}$ is twice the area of the unitarity triangle.

Given the definitions of $\alpha$, $\beta$ and $\gamma$ for the
three inner angles of the CKM unitarity triangle under discussion,
it is also easy to obtain
\begin{eqnarray}
{\bf v}^{}_u = - {\bf v}^{}_c \cdot \frac{\sin\beta}{\sin\alpha}
\cdot e^{+{\rm i} \gamma} \; ,
\quad
{\bf v}^{}_t = - {\bf v}^{}_c \cdot \frac{\sin\gamma}{\sin\alpha}
\cdot e^{-{\rm i} \beta} \; .
\label{2.6}
%     (2.6)
\end{eqnarray}
The imaginary and real parts of ${\bf v}^{}_u + {\bf v}^{}_t$ have
already been given in Eq.~(\ref{2.4}). In comparison, the imaginary
and real parts of ${\bf v}^{}_t - {\bf v}^{}_u$ turn out to be
\begin{eqnarray}
{\rm Im} \left({\bf v}^{}_t - {\bf v}^{}_u\right) =
\frac{2 \sin\beta\sin\gamma}{\sin\alpha} \cdot {\bf v}^{}_c \; ,
\quad
{\rm Re} \left({\bf v}^{}_t - {\bf v}^{}_u\right) =
\frac{\sin\left(\beta - \gamma\right)}{\sin\alpha} \cdot {\bf v}^{}_c \; .
\label{2.7}
%     (2.7)
\end{eqnarray}
Working with random patterns of the CKM matrix, the authors of
Ref.~\cite{Grossman:2020qrp} have observed two visible structures
corresponding respectively to $\theta^{}_y = \theta^{}_z$ (or
$\rho = 1/2$) and $\theta^{}_z = \theta^{}_x$ (or $A = 1$), where
$\rho$ and $A$ are the Wolfenstein parameters~\cite{Wolfenstein:1983yz}.
Such structures roughly point to an isosceles unitarity triangle with
$\beta = \gamma$, but they have definitely been ruled out. 
%%%%%%%%%%%%%%%%%%%%%%%%%%%%% Figure 3 %%%%%%%%%%%%%%%%%%%%%%%%%%%%%%%%%%%%%
\begin{figure}[t]
\begin{center}
\includegraphics[width=6.3cm]{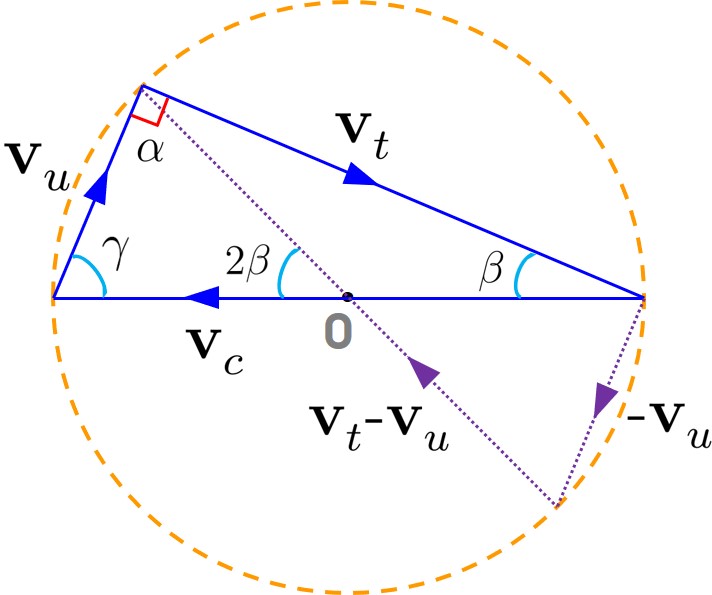}
\vspace{-0.1cm}
\caption{The {\it right} CKM unitarity triangle defined by
${\bf v}^{}_u + {\bf v}^{}_c + {\bf v}^{}_t = 0$ with $\alpha = \pi/2$,
which assures the moduli of ${\bf v}^{}_c$ and ${\bf v}^{}_t -
{\bf v}^{}_u = -{\bf v}^{}_c \hspace{0.05cm} e^{-{\rm i} 2\beta}$
to be the diameters of the same circle.}
\label{fig3}
\end{center}
\end{figure}
%%%%%%%%%%%%%%%%%%%%%%%%%%%%%%%%%%%%%%%%%%%%%%%%%%%%%%%%%%%%%%%%%%%%%%%%

On the other hand, the Jarlskog invariant defined in
Eq.~(\ref{1.3}) can also be expressed in terms of the above geometrical
language as follows:
\begin{eqnarray}
{\cal J} = \left|-{\bf v}^{}_u \times {\bf v}^{}_t\right| =
|V^{}_{ud}| \cdot |V^{}_{ub}| \cdot |V^{}_{td}| \cdot
|V^{}_{tb}| \cdot \sin\alpha \; .
\label{2.8}
%     (2.8)
\end{eqnarray}
One is therefore left with the intriguing result
$\alpha \simeq \pi/2$ by comparing Eq.~(\ref{2.8}) with Eq.~(\ref{1.3}).
Now that $\alpha \simeq \pi/2$ is favored by the present precision
measurements, let us simply assume $\alpha = \pi/2$ to see how the other
two inner angles of the {\it right} unitarity triangle depend on the
CP-violating phase $\phi$. In this limit illustrated
by Fig.~\ref{fig3}, $\gamma = \pi/2 - \beta$ holds and Eq.~(\ref{2.7})
is simplified to
\begin{eqnarray}
{\rm Im} \left({\bf v}^{}_t - {\bf v}^{}_u\right) =
\sin 2\beta \cdot {\bf v}^{}_c \; ,
\quad
{\rm Re} \left({\bf v}^{}_t - {\bf v}^{}_u\right) =
-\cos 2\beta \cdot {\bf v}^{}_c \; .
\label{2.9}
%     (2.9)
\end{eqnarray}
A combination of Eqs.~(\ref{2.1}) and (\ref{2.9}) immediately leads us to
\begin{eqnarray}
\sin 2\beta \hspace{-0.22cm} & = & \hspace{-0.22cm}
\frac{2 \cos\theta^{}_x \sin 2\theta^{}_y \sin\phi}
{\sin^2\theta^{}_x \sin 2\theta^{}_z} \; ,
\nonumber \\
\cos 2\beta \hspace{-0.22cm} & = & \hspace{-0.22cm}
\frac{\left(1 + \cos^2\theta^{}_x\right) \cos 2\theta^{}_y \tan 2\theta^{}_z
- 2 \cos\theta^{}_x \sin 2\theta^{}_y \cos\phi}
{\sin^2\theta^{}_x \tan 2\theta^{}_z} \; . \hspace{0.6cm}
\label{2.10}
%     (2.10)
\end{eqnarray}
Of course, $\sin 2\gamma = \sin 2\beta$ and $\cos 2\gamma = -\cos 2\beta$
can easily be achieved as a simple consequence of $\alpha = \pi/2$.
The direct experimental tests of these two relations will be complementary
to a further experimental test of to what extent $\alpha$ may deviate
from $\pi/2$.

A more special but more interesting case is that $\beta$ and $\gamma$ take
their respective {\it magic} values, namely $\beta = \pi/8$ and
$\gamma = 3\pi/8$~\cite{Harrison:2025rkp}, which are also favored by
current experimental data. In fact,
\begin{eqnarray}
{\cal J} \hspace{-0.22cm} & = & \hspace{-0.22cm}
\left|-{\bf v}^{}_c \times {\bf v}^{}_t\right| =
|V^{}_{cd}| \cdot |V^{}_{cb}| \cdot |V^{}_{td}| \cdot
|V^{}_{tb}| \cdot \sin\beta
\nonumber \\
\hspace{-0.22cm} & = & \hspace{-0.22cm}
\left|-{\bf v}^{}_u \times {\bf v}^{}_c\right| =
|V^{}_{ud}| \cdot |V^{}_{ub}| \cdot |V^{}_{cd}| \cdot
|V^{}_{cb}| \cdot \sin\gamma \; . \hspace{0.5cm}
\label{2.11}
%     (2.11)
\end{eqnarray}
Taking account of Eq.~(\ref{1.1}) and
${\cal J} \simeq 3.16 \cdot 10^{-5}$~\cite{ParticleDataGroup:2026},
we obtain $\beta \simeq 22.88^\circ$ and $\gamma \simeq 66.11^\circ$
from Eq.~(\ref{2.11}). That is why the limits $\beta = \pi/8$ and
$\gamma = 3\pi/8$ are reasonable from a phenomenological point
of view, and they allow us to further simplify Eqs.~(\ref{2.9})
and (\ref{2.10}) as
\begin{eqnarray}
&& {\rm Im} \left({\bf v}^{}_t - {\bf v}^{}_u\right) =
- {\rm Re} \left({\bf v}^{}_t - {\bf v}^{}_u\right) =
\frac{{\bf v}^{}_c}{\sqrt 2} \; , \hspace{1cm}
\nonumber \\
&& \sin\phi = \frac{\sin^2\theta^{}_x \sin 2\theta^{}_z}
{2\sqrt{2} \hspace{0.05cm} \cos\theta^{}_x \sin 2\theta^{}_y} \; .
\label{2.12}
%     (2.12)
\end{eqnarray}
Given the numerical results of $\theta^{}_x$, $\theta^{}_y$, $\theta^{}_z$
and $\phi$ listed in Eq.~(\ref{2.2}), we find that the second relation in
Eq.~(\ref{2.12}) can be decomposed into two approximate relations to a
good degree of accuracy:
\begin{eqnarray}
\sin\phi \simeq \frac{1}{2\sqrt{2}} \tan^2\theta^{}_x \; ,
\quad
\sin 2\theta^{}_y \simeq \cos\theta^{}_x \sin 2\theta^{}_z \; .
\label{2.13}
%     (2.13)
\end{eqnarray}
The first relation in Eq.~(\ref{2.13}) turns out to be in excellent agreement
with the values of $\theta^{}_x$ and $\phi$ given in Eq.~(\ref{2.2}).
Such is not the case for the second one, however. Consequently, we predict
the critical difference $\theta^{}_z - \theta^{}_y \simeq 0.30^\circ$
instead of $0.19^\circ$ by assuming the magic right unitarity triangle.
This numerical discrepancy is certainly tolerable as the limit of
$\alpha = \pi/2$ and $\beta = \pi/8$ can only be regarded as a good
leading-order approximation of the observed values of $\alpha$ and
$\beta$, whose errors have not been taken into account in our
estimates made above.

We are going to understand such interesting parameter correlations by
performing a novel expansion of the CKM matrix $V$ in powers of its four
small parameters in the subsequent section.

\setcounter{equation}{0}
\section{A new expansion of the CKM matrix $V$}

In view of Eq.~(\ref{2.2}), we proceed to expand the CKM matrix $V$ in
terms of the following four small and typical parameters:
\begin{eqnarray}
\xi \equiv \sin\theta^{}_x \; , \quad
\zeta^{}_y \equiv \theta^{}_x - \theta^{}_y
\sim {\cal O}(\xi^2) \; , \quad
\zeta^{}_z \equiv \theta^{}_x - \theta^{}_z
\sim {\cal O}(\xi^2) \; , \quad
\zeta^{}_\phi \equiv \sin\phi \sim {\cal O}(\xi^3) \; ,
\label{3.1}
%     (3.1)
\end{eqnarray}
where $\xi$ is the principal expansion parameter to describe the
hierarchical structure of $V$, $\zeta^{}_y$ and $\zeta^{}_z$ are
responsible for the off-diagonal asymmetry of $V$, and $\zeta^{}_\phi$
characterizes the effect of CP violation.
As all of them are small enough, we may safely expand the nine elements
of $V$ in powers of $\xi$. The explicit analytical approximations
for the four-layer structure of $V$ are
\begin{eqnarray}
&& V^{}_{ud} \simeq 1 - \frac{1}{2}\xi^2 + \frac{3}{8}\xi^4 \; ,
\quad
V^{}_{cs} \simeq 1 - \frac{1}{2}\xi^2 - \frac{1}{8}\xi^4 \; ,
\quad
V^{}_{tb} \simeq
1 - \frac{1}{2}\xi^4 - {\rm i} \hspace{0.05cm} \zeta^{}_\phi \; ,
\hspace{0.8cm}
\nonumber \\
&& V^{}_{us} \simeq
\xi - \frac{1}{2}\xi^3 + \xi^2 \zeta^{}_y \; ,
\quad
V^{}_{cd} \simeq
-\xi + \frac{1}{2}\xi^3 - \xi^2 \zeta^{}_z \; ,
\nonumber \\
&& V^{}_{cb} \simeq \xi^2 - \xi \zeta^{}_z \; ,
\quad
V^{}_{ts} \simeq -\xi^2 + \xi \zeta^{}_y \; ,
\nonumber \\
&& V^{}_{ub} \simeq
\frac{1}{2}\xi^3 - \left(\zeta^{}_y - \zeta^{}_z\right)
- \frac{1}{2}\xi^2 \zeta^{}_z - {\rm i}
\left(\xi - \zeta^{}_y\right) \zeta^{}_\phi \; ,
\nonumber \\
&& V^{}_{td} \simeq
\frac{1}{2}\xi^3 + \left(\zeta^{}_y - \zeta^{}_z\right)
- \frac{1}{2}\xi^2 \zeta^{}_y - {\rm i}
\left(\xi - \zeta^{}_z\right) \zeta^{}_\phi \; ,
\label{3.2}
%     (3.2)
\end{eqnarray}
in which $\zeta^{}_y - \zeta^{}_z = \theta^{}_z - \theta^{}_y
\simeq 0.19^\circ$ is actually of ${\cal O}(\xi^4)$ to ${\cal O}(\xi^3)$.
Then we obtain the off-diagonal asymmetry of $V$ about its
$V^{}_{ud}$-$V^{}_{cs}$-$V^{}_{tb}$ axis and the Jarlskog invariant
of CP violation as
\begin{eqnarray}
&& |V^{}_{us}|^2 - |V^{}_{cd}|^2 =
|V^{}_{cb}|^2 - |V^{}_{ts}|^2 =
|V^{}_{td}|^2 - |V^{}_{ub}|^2
\simeq
\xi^2 \left[2\xi - \left(\zeta^{}_y + \zeta^{}_z\right)
\right] \left(\zeta^{}_y - \zeta^{}_z\right) \simeq
6.2 \times 10^{-5} \; , \hspace{0.15cm}
\nonumber \\
&& {\cal J} \simeq \xi^3 \left[\xi - \left(\zeta^{}_y + \zeta^{}_z\right)
\right] \zeta^{}_\phi \simeq 3.1 \times 10^{-5} \; ,
\label{3.3}
%     (3.3)
\end{eqnarray}
which are essentially compatible with the numerical results given in
Eq.~(\ref{1.3}) and Eq.~(\ref{2.3}).

Substituting the analytical expressions of $V^{}_{\alpha i}$ (for $\alpha =
u, c, t$ and $i = d, s, b$) obtained in Eq.~(\ref{3.2}) into the definitions
of $\alpha$, $\beta$ and $\gamma$, we arrive at the expressions
\begin{eqnarray}
\tan\alpha
\hspace{-0.25cm} & \simeq & \hspace{-0.25cm}
\frac{4 \hspace{0.05cm} \xi^4 \zeta^{}_\phi}{4 \left(\zeta^{}_y
- \zeta^{}_z\right)^2 - \xi^6 + 4 \hspace{0.05cm} \xi^2 \zeta^2_\phi} \; ,
\hspace{0.5cm}
\nonumber \\
\tan\beta
\hspace{-0.25cm} & \simeq & \hspace{-0.25cm}
\frac{2 \hspace{0.05cm} \xi \zeta^{}_\phi}{2
\left(\zeta^{}_y - \zeta^{}_z\right)
+ \xi^3} \; ,
\nonumber \\
\tan\gamma
\hspace{-0.25cm} & \simeq & \hspace{-0.25cm}
\frac{2 \left(\xi - \zeta^{}_y\right) \zeta^{}_\phi}{\xi^3 -
2 \left(\zeta^{}_y - \zeta^{}_z\right)
- \xi^2 \zeta^{}_z} \; ,
\label{3.4}
%     (3.4)
\end{eqnarray}
to a reasonably good degree of accuracy. Taking $\alpha = \pi/2$ and
$\beta = \pi/8$ for the CKM unitarity triangle, or equivalently $\cos\alpha = 0$
and $\tan\beta = \sqrt{2} - 1$, we find that Eq.~(\ref{3.4}) permits us
to obtain two respective correlations between the off-diagonal asymmetry
and the CP-violating phase of $V$:
\begin{eqnarray}
\zeta^{}_y - \zeta^{}_z \simeq \frac{\xi}{2}\sqrt{\xi^4 - 4 \zeta^2_\phi}
\simeq \frac{\xi}{2} \left[2 \left(\sqrt{2} + 1\right)
\zeta^{}_\phi - \xi^2\right] \; .
\label{3.5}
%     (3.5)
\end{eqnarray}
The solution to this equation leads us to the instructive results
\begin{eqnarray}
\zeta^{}_\phi \simeq \frac{\xi^2}{2\sqrt{2}} \; , \quad
\zeta^{}_y - \zeta^{}_z \simeq \frac{\xi^3}{2\sqrt{2}} \; ,
\label{3.6}
%     (3.6)
\end{eqnarray}
which are surely consistent with Eq.~(\ref{3.1}).
Here, it is worth pointing out that the first
expression in Eq.~(\ref{3.6}) can also be derived from the first relation in
Eq.~(\ref{2.13}) in a more straightforward way. If $\gamma = 3\pi/8$ (i.e.,
$\tan\gamma = \sqrt{2} + 1$) is taken into account for the approximate
expression of $\tan\gamma$ in Eq. ~(\ref{3.4}), we may then arrive at
\begin{eqnarray}
\zeta^{}_y \simeq \zeta^{}_z \simeq \left(1 - \frac{1}{\sqrt{2}}\right)
\xi \sim {\cal O}(\xi^2) \; ,
\label{3.7}
%     (3.7)
\end{eqnarray}
after neglecting the relevant higher-order contributions. Consequently,
the second expression in Eq.~(\ref{3.6}) is also compatible with the
second relation in Eq.~(\ref{2.13}), as it should be with respect to
the magic right CKM unitarity triangle.

Of course, the analytical approximations made above are primarily for the sake
of order-of-magnitude illustration. But they are quite instructive and helpful.
For instance, Eq.~(\ref{3.6}) indicates that there is an
underlying correlation $\zeta^{}_y - \zeta^{}_z \simeq \xi \zeta^{}_\phi$, or
equivalently
\begin{eqnarray}
\theta^{}_z - \theta^{}_y \simeq \sin\theta^{}_x \cdot \phi \;
\label{3.8}
%     (3.8)
\end{eqnarray}
for the four parameters of our unique parametrization of the CKM matrix $V$. In
other words, the magic right CKM unitarity triangle emerges thanks to a
simple correlation among the intrinsic flavor parameters. Although this must
be the case in general, we have shown an explicit example of such a kind,
which should be suggestive for possible model building.

\setcounter{equation}{0}
\section{An ansatz for quark mass matrices}

In the framework of the standard electroweak model, the three families of
$Q^{}_{\rm u} = +2/3$ (up-type) and $Q^{}_{\rm d} = -1/3$ (down-type) quark
fields interact with the Higgs field and thus acquire their finite masses
after spontaneous gauge symmetry breaking:
\begin{eqnarray}
-{\cal L}^{}_{\rm mass} =
\overline{\left(q^{}_u \hspace{0.3cm} q^{}_c \hspace{0.3cm} q^{}_t
\right)^{}_{\hspace{0.05cm} \rm L}} \
M^{}_{\rm u} \left(\begin{matrix} q^{}_u \cr q^{}_c \cr q^{}_t\end{matrix}
\right)^{}_{\hspace{-0.1cm}\rm R}
+ \ \overline{\left(q^{}_d \hspace{0.3cm} q^{}_s \hspace{0.3cm} q^{}_b
\right)^{}_{\hspace{0.05cm} \rm L}} \
M^{}_{\rm d} \left(\begin{matrix} q^{}_d \cr q^{}_s \cr q^{}_b\end{matrix}
\right)^{}_{\hspace{-0.1cm}\rm R} \; ,
\label{4.1}
%     (4.1)
\end{eqnarray}
where $q^{}_\alpha$ and $q^{}_i$ (for $\alpha = u, c, t$ and $i = d, s, b$)
stand respectively for the flavor eigenstates of up- and down-type quark fields.
The quark mass matrices
$M^{}_{\rm u}$ and $M^{}_{\rm d}$ are two arbitrary $3\times 3$
matrices, but they can be arranged to be Hermitian via a proper choice of
the flavor basis as a simultaneous unitary transformation of the right-handed
up- and down-type quark fields does not change any physics of the electroweak
interactions~\cite{Frampton:1985qk,Gerard:1986xq,Branco:1988iq}. It is
therefore reasonable for us to focus on the Hermitian textures of $M^{}_{\rm u}$
and $M^{}_{\rm d}$ without loss of generality. In this case the quark mass
matrices are simply diagonalized via the unitary transformations
\begin{eqnarray}
U^\dagger_{\rm u} M^{}_{\rm u} U^{}_{\rm u}
\hspace{-0.25cm} & = & \hspace{-0.25cm} \widehat{M}^{}_{\rm u} \equiv
{\rm Diag}\left\{ m^{}_u , m^{}_c , m^{}_t\right\} \; ,
\nonumber \\
U^\dagger_{\rm d} M^{}_{\rm d} U^{}_{\rm d}
\hspace{-0.25cm} & = & \hspace{-0.25cm} \widehat{M}^{}_{\rm d} \equiv
{\rm Diag}\left\{ m^{}_d , m^{}_s , m^{}_b\right\} \; , \hspace{0.5cm}
\label{4.2}
%     (4.2)
\end{eqnarray}
and hence quark flavor mixing and CP violation appear in the weak charged-current
interactions as described by the CKM matrix $V = U^\dagger_{\rm u} U^{}_{\rm d}$
in Eq.~(\ref{1.1}). It is generally expected that three flavor mixing angles of $V$
depend on the quark mass ratios via Eq.~(\ref{4.2}), but the explicit dependence
of this kind must be model-dependent (see Refs.~\cite{Weinberg:1977hb,
Fritzsch:1977za,Fritzsch:1977vd} for example).

From the point of view of model building, one should first determine the specific
textures of $M^{}_{\rm u}$ and $M^{}_{\rm d}$ based on a category of flavor
symmetries or some other organizing principles and then derive quark masses and the
pattern of $V$~\cite{Xing:2020ijf}. Different from those previous studies which
were simply along this line of thoughts, here we follow an inverse way to
reconstruct the Hermitian structures of $M^{}_{\rm u}$ and $M^{}_{\rm d}$ from
$\widehat{M}^{}_{\rm u}$, $\widehat{M}^{}_{\rm d}$ and $V$. We conjecture that
the textures of $M^{}_{\rm u}$ and $M^{}_{\rm d}$ obey the up-down
parallelism~\cite{Fritzsch:2017tyf}, and thus decompose the patterns of
$U^{}_{\rm u}$ and $U^{}_{\rm d}$ as
\begin{eqnarray}
U^{}_{\rm u}
\hspace{-0.25cm} & = & \hspace{-0.25cm}
\left( \begin{matrix} c^{}_{\rm u} & -s^{}_{\rm u} & 0 \cr
s^{}_{\rm u} & c^{}_{\rm u} & 0 \cr
0 & 0 & e^{{\rm i}\phi^{}_{\rm u}} \cr\end{matrix} \right)
\left( \begin{matrix} c^{}_y & 0 & -s^{}_y \cr
0 & \hspace{0.115cm} 1 \hspace{0.115cm} & 0 \cr s^{}_y & 0 & c^{}_y \cr
\end{matrix} \right) \; ,
\nonumber \\
U^{}_{\rm d}
\hspace{-0.25cm} & = & \hspace{-0.25cm}
\left( \begin{matrix} c^{}_{\rm d} & -s^{}_{\rm d} & 0 \cr
s^{}_{\rm d} & c^{}_{\rm d} & 0 \cr
0 & 0 & e^{{\rm i}\phi^{}_{\rm d}} \cr\end{matrix} \right)
\left( \begin{matrix} c^{}_z & 0 & -s^{}_z \cr
0 & \hspace{0.115cm} 1 \hspace{0.115cm} & 0 \cr s^{}_z & 0 & c^{}_z \cr
\end{matrix} \right) \; , \hspace{0.7cm}
\label{4.3}
%     (4.3)
\end{eqnarray}
where
\begin{eqnarray}
\theta^{}_{\rm u} = Q^{}_{\rm u} \theta^{}_x \; , \quad
\theta^{}_{\rm d} = Q^{}_{\rm d} \theta^{}_x \; , \quad
\phi^{}_{\rm u} = Q^{}_{\rm u} \phi \; , \quad
\phi^{}_{\rm d} = Q^{}_{\rm d} \phi \;
\label{4.4}
%     (4.4)
\end{eqnarray}
are taken as a purely phenomenological assumption
%%%%%%%%%%%%%%%%%%%%%%%%%%%%%%%%%%%%%%%%%%%%%%%%%%%%%%%%%%%%%%%%%%%%%%%%%%%%%%%
\footnote{It has been argued that some differences between the $Q^{}_{\rm u} = +2/3$
and $Q^{}_{\rm d} = -1/3$ quark sectors might simply hint at a difference between
their electric charges in an underlying dynamical model which can interpret the
observed quark flavor structure, rather than a fundamental difference between the
two sectors~\cite{Fishbane:1992ge}.},
%%%%%%%%%%%%%%%%%%%%%%%%%%%%%%%%%%%%%%%%%%%%%%%%%%%%%%%%%%%%%%%%%%%%%%%%%%%%%%%
to assure $\theta^{}_x = \theta^{}_{\rm u} - \theta^{}_{\rm d}$ and
$\phi = \phi^{}_{\rm u} - \phi^{}_{\rm d}$. Then
$M^{}_{\rm u} = U^{}_{\rm u} \widehat{M}^{}_{\rm u} U^\dagger_{\rm u}$
and $M^{}_{\rm d} = U^{}_{\rm d} \widehat{M}^{}_{\rm d} U^\dagger_{\rm d}$
can be reconstructed from the quark masses and parameters of $V$ without any
other uncertainties. Namely,
\begin{eqnarray}
M^{}_{\rm u}
\hspace{-0.25cm} & = & \hspace{-0.25cm}
m^{}_t \left( \begin{matrix} \kappa^{}_u c^{2}_{\rm u} c^2_y
+ \kappa^{}_c s^2_{\rm u} + c^{2}_{\rm u} s^2_y &
\left(\kappa^{}_u c^2_y - \kappa^{}_c + s^2_y\right)
c^{}_{\rm u} s^{}_{\rm u} &
\left(\kappa^{}_u - 1\right) c^{}_{\rm u} c^{}_y s^{}_y
e^{-{\rm i}\phi^{}_{\rm u}} \cr
\left(\kappa^{}_u c^2_y - \kappa^{}_c + s^2_y\right)
c^{}_{\rm u} s^{}_{\rm u} &
\kappa^{}_u s^{2}_{\rm u} c^2_y
+ \kappa^{}_c c^2_{\rm u} + s^{2}_{\rm u} s^2_y &
\left(\kappa^{}_u - 1\right) s^{}_{\rm u} c^{}_y s^{}_y
e^{-{\rm i}\phi^{}_{\rm u}} \cr
\left(\kappa^{}_u - 1\right) c^{}_{\rm u} c^{}_y s^{}_y
e^{{\rm i}\phi^{}_{\rm u}} &
\left(\kappa^{}_u - 1\right) s^{}_{\rm u} c^{}_y s^{}_y
e^{{\rm i}\phi^{}_{\rm u}} &
\kappa^{}_u s^2_y + c^2_y \cr\end{matrix}\right) \; ,
\nonumber \\
M^{}_{\rm d}
\hspace{-0.25cm} & = & \hspace{-0.25cm}
m^{}_b \left( \begin{matrix} \kappa^{}_d c^{2}_{\rm d} c^2_z
+ \kappa^{}_s s^2_{\rm d} + c^{2}_{\rm d} s^2_z &
\hspace{0.06cm} \left(\kappa^{}_d c^2_z - \kappa^{}_s + s^2_z\right)
c^{}_{\rm d} s^{}_{\rm d} \hspace{0.06cm} &
\left(\kappa^{}_d - 1\right) c^{}_{\rm d} c^{}_z s^{}_z
e^{-{\rm i}\phi^{}_{\rm d}} \cr
\left(\kappa^{}_d c^2_z - \kappa^{}_s + s^2_z\right)
c^{}_{\rm d} s^{}_{\rm d} &
\kappa^{}_d s^{2}_{\rm d} c^2_z
+ \kappa^{}_s c^2_{\rm d} + s^{2}_{\rm d} s^2_z &
\left(\kappa^{}_d - 1\right) s^{}_{\rm d} c^{}_z s^{}_z
e^{-{\rm i}\phi^{}_{\rm d}} \cr
\left(\kappa^{}_d - 1\right) c^{}_{\rm d} c^{}_z s^{}_z
e^{{\rm i}\phi^{}_{\rm d}} &
\left(\kappa^{}_d - 1\right) s^{}_{\rm d} c^{}_z s^{}_z
e^{{\rm i}\phi^{}_{\rm d}} &
\kappa^{}_d s^2_z + c^2_z \cr\end{matrix}\right) \; , \hspace{0.7cm}
\label{4.5}
%     (4.5)
\end{eqnarray}
where
\begin{eqnarray}
&& \kappa^{}_u \equiv \frac{m^{}_u}{m^{}_t} \simeq 7.31 \times 10^{-6} \; ,
\quad
\kappa^{}_c \equiv \frac{m^{}_c}{m^{}_t} \simeq 3.68 \times 10^{-3} \; ,
\nonumber \\
&& \kappa^{}_d \equiv \frac{m^{}_d}{m^{}_b} \simeq 9.40 \times 10^{-4} \; ,
\quad
\kappa^{}_s \equiv \frac{m^{}_s}{m^{}_b} \simeq 1.87 \times 10^{-2} \; ,
\hspace{1cm}
\label{4.6}
%     (4.6)
\end{eqnarray}
together with $m^{}_t \simeq 168.26 ~{\rm GeV}$ and $m^{}_b \simeq 2.84
~{\rm GeV}$ at the $\mu = M^{}_Z$ scale~\cite{Xing:2007fb,Huang:2020hdv}.
A remarkable feature of $M^{}_{\rm u}$ and $M^{}_{\rm d}$ turns out to be
\begin{eqnarray}
\frac{\left(M^{}_{\rm u}\right)^{}_{23}}{\left(M^{}_{\rm u}\right)^{}_{13}}
= \frac{\left(M^{}_{\rm u}\right)^{}_{32}}{\left(M^{}_{\rm u}\right)^{}_{31}}
= \tan\theta^{}_{\rm u} \; ,
\quad
\frac{\left(M^{}_{\rm d}\right)^{}_{23}}{\left(M^{}_{\rm d}\right)^{}_{13}}
= \frac{\left(M^{}_{\rm d}\right)^{}_{32}}{\left(M^{}_{\rm d}\right)^{}_{31}}
= \tan\theta^{}_{\rm d} \; ,
\label{4.7}
%     (4.7)
\end{eqnarray}
where $\tan\theta^{}_{\rm u} \simeq -2 \tan\theta^{}_{\rm d}$ as can be
easily seen from Eq.~(\ref{4.4}).
Substituting Eqs.~(\ref{2.2}), (\ref{4.4}) and (\ref{4.6}) into Eq.~(\ref{4.5}),
we arrive at
\begin{eqnarray}
M^{}_{\rm u}
\hspace{-0.25cm} & \simeq & \hspace{-0.25cm}
m^{}_t \left( \begin{matrix} 3.17 \cdot 10^{-2} &
4.34 \cdot 10^{-3} &
-1.75 \cdot 10^{-1} \cdot e^{-{\rm i} \hspace{0.05cm} 0.75^\circ} \cr
4.34 \cdot 10^{-3} &
4.35 \cdot 10^{-3} &
-2.71 \cdot 10^{-2} \cdot e^{-{\rm i} \hspace{0.05cm} 0.75^\circ} \cr
-1.75 \cdot 10^{-1} \cdot e^{{\rm i} \hspace{0.05cm} 0.75^\circ} &
-2.71 \cdot 10^{-2} \cdot e^{{\rm i} \hspace{0.05cm} 0.75^\circ} &
9.68 \cdot 10^{-1} \cr\end{matrix}\right) \; ,
\nonumber \\
M^{}_{\rm d}
\hspace{-0.25cm} & \simeq & \hspace{-0.25cm}
m^{}_b \left( \begin{matrix} 3.43 \cdot 10^{-2} &
-1.21 \cdot 10^{-3} &
-1.79 \cdot 10^{-1} \cdot e^{{\rm i} \hspace{0.05cm} 0.37^\circ} \cr
-1.21 \cdot 10^{-3} &
1.88 \cdot 10^{-2} &
1.38 \cdot 10^{-2} \cdot e^{{\rm i} \hspace{0.05cm} 0.37^\circ} \cr
-1.79 \cdot 10^{-1} \cdot e^{-{\rm i} \hspace{0.05cm} 0.37^\circ} &
1.38 \cdot 10^{-2} \cdot e^{-{\rm i} \hspace{0.05cm}
0.37^\circ} &
9.66 \cdot 10^{-1} \cr\end{matrix}\right) \; . \hspace{0.8cm}
\label{4.7}
%     (4.7)
\end{eqnarray}
It is obvious that the textures of these two quark mass
matrices are not very hierarchical, and the relevant CP-violating
phases are rather small. This observation coincides with the given
pattern of $V$, but whether it is useful for building a concrete
model remains unclear.

In particular, we find that the magic right CKM unitarity triangle
does not directly point to very concise textures of $M^{}_{\rm u}$ and
$M^{}_{\rm d}$. The reason is simply that these two matrices are
reconstructed with the parameters of $V$ instead of $\alpha$ and $\beta$
themselves, together with the up- and down-type quark masses. A change of the
parametrization of $V$ cannot help much in this regard~\cite{Harrison:2025rkp}.

But it is widely recognized that different masses of the up- and down-type
quarks are attributed to different strengths of their Yukawa interactions with
the same Higgs field in the standard model. This kind of difference may
certainly give rise to some slight mismatches between the two quark sectors,
even though the structures of their Yukawa coupling (or mass) matrices are
exactly parallel for the same dynamical reason. As a natural consequence of
such small up-down mismatches, the CKM matrix $V$ showing up in the weak
charged-current interactions is quite close to the identity matrix $I$. In
fact, it is just the slight deviation of $V$ from $I$ that characterizes all
the observed effects of quark flavor mixing and CP violation.

Finally, let us  make some brief comments on the stability of quark mass
matrices against the energy scale. It is known that $\kappa^{}_u$ and
$\kappa^{}_c$ essentially have the same running behavior as described by the
one-loop renormalization-group equations (RGEs), so do $\kappa^{}_d$ and
$\kappa^{}_s$~\cite{Fritzsch:1999ee}. On the other hand, $\theta^{}_y$
and $\theta^{}_z$ essentially have the same RGE running effects, while
$\theta^{}_x$ and $\phi$ are essentially stable at the one-loop
level~\cite{Gerard:2012ft}. So only $|V^{}_{ub}|$, $|V^{}_{cb}|$,
$|V^{}_{td}|$ and $|V^{}_{ts}|$ are sensitive to the RGE
evolution, implying that $\alpha$, $\beta$ and $\gamma$
of the CKM unitarity triangle are basically stable~\cite{Xing:2009eg}.
Given the smallness of three flavor mixing angles and four quark
mass ratios appearing in Eq.~(\ref{4.5}), one may easily see that mainly
the $(1,3)$, $(2,3)$, $(3,1)$ and $(3,2)$ entries of $M^{}_{\rm u}$ or
$M^{}_{\rm d}$ are sensitive to the RGE running effects, consistent with
the running behaviors of the CKM matrix elements.

\setcounter{equation}{0}
\section{Summary}

Motivated by the very fact that current precision measurements are in favor
of the ``magic" values $\alpha \simeq \pi/2$, $\beta \simeq \pi/8$ and
$\gamma \simeq 3\pi/8$ for the three inner angles of the well-known CKM
unitarity triangle, we have taken a fresh look at the geometry of this
triangle, explored its interesting limit to become ``magic",
and examined how the layered structure of quark flavor mixing
is interrelated with its ``magic" features. In doing so we have adopted
a unique Euler-like parametrization of the CKM matrix $V$ which
assures its CP-violating phase $\phi$ to be located in its four ``corner"
elements and the base of the unitarity triangle under discussion to be
automatically real. The smallness of $\phi$ and three flavor mixing angles
$\theta^{}_x$, $\theta^{}_y$ and $\theta^{}_z$ in our parametrization
allows us to expand $V$ in a way which is quite different from the
Wolfenstein expansion of $V$. We have therefore found that the magic results
$\alpha \simeq \pi/2$ and $\beta \simeq \pi/8$ can naturally emerge if the
conditions $\phi \simeq \sin^2\theta^{}_x/\left(2\sqrt{2}\right)$ and
$\theta^{}_y - \theta^{}_z \simeq \sin^3\theta^{}_x/\left(2\sqrt{2}\right)$
are satisfied, implying an intrinsic correlation between the
off-diagonal asymmetry and CP-violating phase of $V$. We have also
presented an ansatz for Hermitian quark mass matrices whose textures obey
the up-down parallelism and can be fully fixed with the quark masses and
quark flavor parameters of our parametrization.

One might wonder whether the limit of $\alpha = \pi/2$ and $\beta = \pi/8$ (or
$\gamma = 3\pi/8$) is just a kind of digital game for the CKM unitarity
triangle under discussion. We believe that
this special shape of the unitarity triangle is intriguing not
only because it is favored by current experimental data but also because
it is suggestive of possible flavor symmetries behind the magic numbers
like $\pi/2$, $\pi/4$ and $\pi/8$~\cite{Harrison:2025rkp,Barger:2026oop,
Arkani-Hamed:2026uos,Xing:2026dim}. So it makes
sense to build realistic models of quark flavor mixing and CP
violation by taking $\alpha : \beta : \gamma = 4:1:3$ as a reasonable
starting point or flavor symmetry limit. In this case
slight flavor symmetry breaking effects are expected to emerge either
spontaneously or explicitly for a given model, and they might even help
fit data to a better degree of accuracy.

It is worth emphasizing that the inner angles of a CKM unitarity triangle
are basis-independent, while the flavor mixing angles and CP-violating
phase in a given parametrization of $V$ are basis-dependent. That is why the
``magic" values of the former do not mean that the individual values of
the latter are also ``magic", or vice versa. But it is widely accepted that
a proper parametrization of $V$ may help understand the flavor structures
of quark mass matrices and their potential relations with the observable
quantities in a more convenient or transparent way. We have shown that
this is the case for the parametrization adopted in this work, at least
to a large extent.

\section*{Acknowledgments}

One of us (JMG) would like to thank Andrzej Buras and Fabio Maltoni for
useful discussions, and the other (ZZX) is grateful to Di Zhang for
interesting communications. This work was supported in part by the National
Natural Science Foundation of China under Grant No. 12535007, and by the
Scientific and Technological Innovation Program of the Institute of High
Energy Physics under Grant No. E55457U2.

\end{document}